\documentclass[aps,prd,12pt,preprint,superscriptaddress,preprintnumbers,nofootinbib,floatfix,longbibliography]{revtex4-1}

\usepackage[T1]{fontenc}
\usepackage[utf8]{inputenc}
\usepackage[english]{babel}
\usepackage{amsmath,amsthm,amssymb,amsfonts,mathrsfs,amsbsy,bm}
\usepackage{tensor}
\usepackage{slashed}
 \usepackage{mathrsfs,tikz} 
\usepackage{esint}
\usepackage[a4paper, margin=1.5cm]{geometry}
\usepackage{cancel}
\usepackage{placeins}
\usepackage{graphicx}
\usepackage{multirow}
\usepackage{array}
\usepackage{booktabs}
\usepackage{makecell}
\usepackage{xcolor}
\colorlet{BLUE}{blue}
\usepackage{tikz}
\usetikzlibrary{quotes,angles,arrows,decorations.markings,decorations.pathmorphing}
\usepackage{hyperref}
\hypersetup{colorlinks=true,breaklinks=true,citecolor=blue,linkcolor=[rgb]{0,0.5,0.9},urlcolor=blue}
\graphicspath{{figures/}}

\newcommand{\be}{\begin{equation}}
\newcommand{\ee}{\end{equation}}
\newcommand{\Be}{\begin{eqnarray}}
\newcommand{\Ee}{\end{eqnarray}}

\newcommand{\mincir}{\raise-3.truept\hbox{\rlap{\hbox{$\sim$}}\raise4.truept\hbox{$<$}\ }}
\newcommand{\magcir}{\raise-3.truept\hbox{\rlap{\hbox{$\sim$}}\raise4.truept\hbox{$>$}\ }}

\providecommand{\U}[1]{}
\newcommand{\dd}{\mathrm{d}}

\newcommand{\ie}{\begin{equation}}
\newcommand{\fe}{\end{equation}}
\newcommand{\se}{\begin{eqnarray}}
\newcommand{\ff}{\end{eqnarray}}

\newcommand{\cK}{\mathcal{K}}
\newcommand{\cI}{\mathcal{I}}
\newcommand{\cJ}{\mathcal{J}}
\newcommand{\cH}{\mathcal{H}}
\newcommand{\cE}{\mathcal{E}}

\newread\paperbibsource
\newwrite\paperbibcopy
\newcommand{\preparepaperbibliography}{\immediate\openin\paperbibsource=bib.tex\relax\immediate\openout\paperbibcopy=\jobname-references.bib\relax\begingroup\endlinechar=-1\relax\loop\unless\ifeof\paperbibsource\readline\paperbibsource to\paperbibline\immediate\write\paperbibcopy{\paperbibline}\repeat\endgroup\immediate\closein\paperbibsource\immediate\closeout\paperbibcopy}

\begin{document}
\emergencystretch=4em
\usetikzlibrary{arrows.meta,patterns}


\title{Exact dyonic black holes in bumblebee gravity with Chern--Simons electrodynamics}

\author{A. A. Ara\'{u}jo Filho}
\email{dilto@fisica.ufc.br}
\affiliation{Departamento de F\'isica, Universidade Federal da Para\'iba, Caixa Postal 5008, 58051--970, Jo\~ao Pessoa, Para\'iba, Brazil.}
\affiliation{Departamento de F\'isica, Universidade Federal de Campina Grande, Caixa Postal 10071, 58429--900 Campina Grande, Para\'iba, Brazil.}
\affiliation{Center for Theoretical Physics, Khazar University, 41 Mehseti Street, Baku, AZ-1096, Azerbaijan.}


\date{\today}


\begin{abstract}
We construct exact static and spherically symmetric dyonic black holes in metric bumblebee gravity with a gauge invariant Chern--Simons interaction generated by the vector norm. At nonzero curvature coupling, the field equations determine $B_\mu B^\mu=s+c/r$ and a supporting polynomial potential with a degenerate local minimum. Direct integration in the fixed reconstructed action establishes completeness within the closed mixed sector and fixes secondary mass and charge relations. The resulting lapse has inverse fourth and fifth power corrections with nonzero electric and magnetic Coulomb amplitudes. In the identified sign domain, the metric has a unique simple horizon with $r_h>2M$. We obtain real exteriors approaching timelike, spacelike, and nonzero null vacua, including asymptotically flat timelike solutions, and construct their smooth future metric horizon extension. The radial tensor characteristics identify propagation horizons distinct from the metric horizon, while the covariant surface charge determines the conserved energy at fixed asymptotic data. Moreover, an exact dimensionless relation isolates the Lorentz violating horizon correction from the secondary mass scale. A separate minimal quadratic model embeds the known quasitopological electromagnetic dyon in a dynamical bumblebee configuration with an independent vector field strength charge and an explicit exterior optical domain.
\end{abstract}

\maketitle




\section{Introduction}
\label{sec:introduction}

Electromagnetic charge changes both the curvature and the horizon structure of a black hole. In static Einstein Maxwell theory, the Reissner Nordstr\"om geometry ties this response to an inverse second power of the radius in the lapse, with its uniqueness established under the corresponding electrovacuum assumptions \cite{Israel1968}. The connection between surface gravity and Hawking temperature gives the horizon a thermodynamic interpretation \cite{BardeenCarterHawking1973,Hawking1975}. A dynamical preferred vector changes the charged geometry through its stress, vacuum data, and coupling to curvature.

A preferred direction can emerge through spontaneous Lorentz symmetry breaking, as originally investigated in string theory \cite{KosteleckySamuel1989}. The Standard Model Extension incorporates the associated operators into particle physics and gravity \cite{ColladayKostelecky1997,ColladayKostelecky1998,Kostelecky2004}, while covariant theories with dynamical preferred frames describe the vector as part of the gravitational system \cite{JacobsonMattingly2001}. In this setting, the vacuum selects a local direction and the field equations determine its response to curvature. The gravitational effective theory connects such coefficients to precision tests \cite{BaileyKostelecky2006}; pulsar timing and gravitational wave propagation provide complementary probes of the resulting preferred direction effects \cite{Shao2014,DongWangShao2024,KosteleckyMewes2016}.

Bumblebee gravity expresses this mechanism through a vector potential and a nonminimal coupling to the Ricci tensor. Its spontaneous vacuum supports Nambu Goldstone and massive excitations, with their gravitational roles determined by the kinetic and potential terms \cite{BluhmKostelecky2005,BluhmFungKostelecky2008}. Early vacuum constructions established explicit vector induced modifications of spherical geometries \cite{BertolamiParamos2005}. The radial Schwarzschild type solution of Casana et al. \cite{Casana2018} was followed by cosmological constant extensions, gradient vector constructions, and broader static spherical solutions \cite{MalufNeves2021,PoulisSoares2022,XuLiangShao2023}. More recently, temporal configurations and lightlike or spacelike vacuum values have been investigated explicitly \cite{LiZhuTimelike2026,LiuNull2026}, and the constant norm vacuum sector with a general two component expectation value has been classified \cite{ZhuLiClassification2026}. Analytic asymptotically flat black holes with a purely temporal vector have also been obtained \cite{YangMaiLiangShao2026}.

The stationary sector includes solutions constructed to first order in rotation, with the corresponding rotational corrections to wave absorption \cite{DingChen2021}. Generating methods for closed vectors at their vacuum norm also produce exact stationary deformations, including charged rotating geometries with a cosmological constant \cite{PoulisSoares2022,Ovcharenko2026}. The role of the potential extends to cosmological constant solutions in three and four dimensions \cite{Valtancoli2025}. Higher dimensional anti de Sitter type black holes and regularized Gauss Bonnet extensions connect Lorentz violating couplings to horizon thermodynamics and phase transitions \cite{DingShiChenZhouLiu2023,DingChenFu2022}. In three dimensions, rotating BTZ type solutions further relate the vector contribution to conserved charges and asymptotic symmetry algebras \cite{DingBTZ2023,DingCharges2025}.

Matter couplings and spacetime topology introduce further black hole and wormhole configurations. Global monopoles introduce a topological charge into the horizon and optical geometry \cite{GulluOvgun2022}, while dimensional reduction and dilaton interactions yield charged solutions with de Sitter and Lifshitz asymptotics \cite{LessaSilva2023,LessaSilvaLifshitz2024}. Exact traversable wormholes \cite{OvgunJusufiSakalli2019} and related $k$ essence black bounce constructions \cite{PereiraEtAlBumblebeeBounce2025} explore geometries with a minimum areal radius. A recent Simpson Visser construction joins wormholes and black bounces within one action containing a phantom scalar and magnetic nonlinear electrodynamics \cite{AraujoFilhoSimpsonVisser2026}, and planar solutions with temporal and radial vector components have also been reported \cite{StepanenkoPlanar2026}. Environmental studies address dark matter spikes and relativistically evolved matter distributions around existing bumblebee backgrounds \cite{CapozzielloZareMotaHassanabadi2023,YuWangDarkMatter2025}. Noncommutative geometries have additionally been proposed through mass smearing and Moyal twist deformations, providing backgrounds for superradiance, photon orbit, and lensing calculations \cite{JhaRahamanNoncommutative2022,AraujoFilhoFlightNC2026}.

In the metric affine formulation, the connection is varied independently and the bumblebee vector determines a disformal relation between the physical and auxiliary metrics \cite{DelhomNascimentoOlmoPetrovPorfirio2021}. Exact spherical and stationary axisymmetric vacua have been derived in this setting \cite{AraujoFilhoNascimentoPetrovPorfirio2023,AraujoFilhoNascimentoPetrovPorfirio2024}. Their applications include accretion and neutrino propagation \cite{LambiaseMastrototaroPantigOvgun2023}, wave scattering and absorption \cite{HeidariMacedoAraujoFilhoHassanabadi2024}, and rotating black hole images \cite{NascimentoOliveiraPetrovPorfirioQueiroz2026}. The linearized metric affine theory also gives orientation dependent tensor wave propagation and emission \cite{AraujoFilhoAffineWaves2026}. The present construction develops the complementary metric theory with a Levi Civita connection.

The gravitational consequences of these backgrounds extend from particle trajectories to wave dynamics. Photon orbits, weak and strong lensing, and travel time delays respond to the conical geometry and vacuum amplitudes \cite{AraujoFilhoEtAl2026Aspects}, while shadow observations and inspirals with an extreme mass ratio probe vector supported geometries \cite{XuLiangShaoEHT2023,LiangXuMaiShao2023}. Quasinormal spectra and coupled metric and vector perturbations characterize oscillations and stability domains \cite{OliveiraDantasAlmeida2021,MaiXuLiangShao2024}. Charged backgrounds also exhibit coupled gravitational and electromagnetic ringdown channels \cite{LiLiuGuoLiu2026QNMs}. Greybody factors and Hawking emission describe their radiative response \cite{SinghSingh2024}, and extended thermodynamic analyses identify conjugate vector variables \cite{MaiXuLiangShao2023}.

Generalized bumblebee models identify transverse vector excitations with photons whose propagation depends on the preferred direction \cite{Seifert2010}, while one loop calculations determine the vector self energy for a smooth quadratic potential \cite{MalufSilvaAlmeida2015}. With an independent electromagnetic field, parity even nonminimal interactions support charged spherical and slowly rotating black holes \cite{LiuCharged2025}. Nonlinear electrodynamics further admits charged geometries and regular configurations with a fixed norm radial vector \cite{LiLuNLED2026}. The fully regular Born--Infeld example in that construction connects an anti de Sitter core to a conical vacuum through a horizonless geometry.

Parity odd electrodynamics supplies a further connection between electromagnetic fields and preferred directions. Gravitational electromagnetic couplings and axion electrodynamics accommodate the invariant $F_{\mu\nu}\widetilde F^{\mu\nu}$ \cite{Ni1977,Wilczek1987}, while the four dimensional Carroll Field Jackiw modification introduces a preferred one form directly into the photon equations \cite{CFJ1990}. Polarization measurements and the effective photon theory relate these interactions to birefringence, dispersion, and anisotropy \cite{CarrollField1991,KosteleckyMewes2002,KosteleckyMewes2009}. The causal character of the coefficient influences propagation and spacetime symmetries \cite{AdamKlinkhamer2001,HaritonLehnert2007,Lehnert2010}; classical electromagnetic solutions and propagation on curved backgrounds extend this description \cite{Belich2003,KantKlinkhamer2005}. Dynamical two vector models have also incorporated electromagnetic Chern--Simons interactions into gravity and cosmology \cite{HaghaniHarkoShahidi2017}.

With a dynamical coefficient, dyonic fields allow the parity odd interaction to affect a static spherical geometry through a nonzero $F_{\mu\nu}\widetilde F^{\mu\nu}$. The dependence of monopole electric charge on a vacuum angle \cite{Witten1979}, early calculations of axion hair around dyons \cite{CampbellKaloperOlive1991}, and subsequent axionic black hole solutions \cite{Fernandes2019} illustrate different forms of this response. Nonlinear electromagnetic theories also develop rich electric and magnetic duality structures \cite{GibbonsRasheed1995}. In particular, quasitopological electromagnetism modifies the dyonic geometry through a quartic interaction and admits black holes with several horizons \cite{LiuMaiLiLu2020,CisternaGiribetOlivaPallikaris2020}, including a quartically degenerate configuration \cite{Hod2024}.

The bumblebee norm offers a dynamical origin for the electromagnetic coefficient. With $X=B_\mu B^\mu$, an interaction $\Theta(X)F_{\mu\nu}\widetilde F^{\mu\nu}$ generates the exact Chern--Simons one form $k=\mathrm{d}\Theta$ and preserves electromagnetic gauge invariance. Its electric displacement depends on the magnetic flux and the local norm, while its metric variation supplies stress through the dependence on $X$. The supporting potential, norm profile, and geometry are determined together by the independent field equations. In this regard, a varying norm connects the parity odd electromagnetic response to the nonminimal curvature coupling. The causal character of $B_\mu$ and that of $k_\mu$ describe distinct aspects of this construction.

In this work, we construct an exact nonminimal dyonic family with a closed vector carrying temporal and radial components. The spherical equations give $X=s+c/r$ and reduce the metric problem to a linear differential equation. Reconstructing the supporting potential fixes secondary relations among the mass parameter and electromagnetic charges within one action. Its local vacuum condition selects inverse fourth and fifth power corrections to the lapse together with nonzero electric and magnetic Coulomb amplitudes. Direct integration in the fixed action establishes completeness within the stated closed mixed sector. We use xAct and xTras to derive the covariant equations before imposing symmetry \cite{MartinGarcia2008,Brizuela2009,Nutma2014}; independent component calculations evaluate the complete backgrounds. A separate quadratic model at zero curvature coupling gives a dynamical bumblebee embedding of the known quasitopological electromagnetic dyon, including an independent vector field strength charge.

Furthermore, the nonminimal family admits real exteriors approaching timelike, spacelike, and nonzero null vacua, with a spacelike induced Chern--Simons coefficient. We establish a unique simple metric horizon for both signs allowed by $\xi c<0$, obtain its surface gravity temperature, and construct the smooth future extension of the complete fields. Timelike configurations include asymptotically flat geometries with active Lorentz violating and electromagnetic corrections. The radial tensor principal action identifies distinct characteristic surfaces, and the covariant surface charge fixes the energy in a specified boundary ensemble. In addition, an exact normalized horizon relation separates the geometric correction from the secondary mass change.


\section{Theory and independent variation}\label{sec:theory}
\subsection{The dynamical norm and the electromagnetic interaction}
Initially, let us consider metric bumblebee theory with a Levi Civita connection and independent covectors $B_\mu$ and $A_\mu$. We use natural units, signature $(-,+,+,+)$, $\kappa=8\pi G$, and orientation $\epsilon^{tr\theta\phi}=1/\sqrt{-g}$. Their field strengths are $H_{\mu\nu}=2\nabla_{[\mu}B_{\nu]}$ and $F_{\mu\nu}=2\nabla_{[\mu}A_{\nu]}$. Define $X=B_\mu B^\mu$ and $\cJ=F_{\mu\nu}\widetilde F^{\mu\nu}$, where $\widetilde F^{\mu\nu}=\epsilon^{\mu\nu\alpha\beta}F_{\alpha\beta}/2$. The action is
\begin{equation} S=\int\dd^4x\sqrt{-g}\left[\frac{R+\xi B^\mu B^\nu R_{\mu\nu}}{2\kappa}-\frac14H_{\mu\nu}H^{\mu\nu}-V(X)-\frac14F_{\mu\nu}F^{\mu\nu}-\frac14\Theta(X)\cJ\right].\label{eq:action}\end{equation}
A nonzero vector vacuum selects a preferred local direction and realizes spontaneous particle Lorentz symmetry breaking \cite{KosteleckySamuel1989,ColladayKostelecky1997,ColladayKostelecky1998,Kostelecky2004,BluhmKostelecky2005,BluhmFungKostelecky2008}. The coupling $\xi B^\mu B^\nu R_{\mu\nu}$ transmits this direction to the gravitational equations. The vacuum norm is denoted by $s$: $s=-b^2$ gives a timelike vacuum, $s=b^2$ a spacelike vacuum, and $s=0$ a null vacuum, with $b>0$ in the nonnull cases. A null vacuum has a nonzero vector amplitude.

The electromagnetic interaction in Eq.~\eqref{eq:action} is gauge invariant for arbitrary $B_\mu$. On a potential patch, integration by parts gives $-\frac12\int\Theta F\wedge F=\frac12\int\dd\Theta\wedge A\wedge F+\text{boundary term}$. Its local Chern--Simons coefficient is therefore the exact one form $k=\dd\Theta=\Theta_X\dd X$ \cite{CFJ1990,Wilczek1987}. Here $\Theta(X)$ is a scalar function of the norm. With an ordinary scalar coupling, its product with the pseudoscalar $\cJ$ violates parity. This parity prescription is distinct from the spontaneous Lorentz symmetry breaking associated with the vector vacuum.

The principal construction below solves the nonminimal theory at $\xi\ne0$ with a varying norm and an active dyonic interaction. We derive its potential from the field equations and identify the mass and charge relations belonging to one fixed action. A second exact construction at $\xi=0$ gives the complete mixed spherical family for a quadratic potential. Its metric has a known nonlinear electromagnetic representation, which we identify together with the additional bumblebee fields.

\subsection{Variations with respect to the two covectors and the metric}
The independent variations are performed before imposing symmetry or a vacuum norm. In particular, $\delta X=2B^\mu\delta B_\mu+B_\mu B_\nu\delta g^{\mu\nu}$. Defining $W=V_X+\Theta_X\cJ/4$, the two covector equations become
\begin{equation} \begin{aligned} \cE_A^\nu&=\nabla_\mu(F^{\mu\nu}+\Theta\widetilde F^{\mu\nu})=0,\\ \cE_B^\nu&=\nabla_\mu H^{\mu\nu}+\frac{\xi}{\kappa}B_\mu R^{\mu\nu}-2WB^\nu=0. \end{aligned}\label{eq:vector_eqs}\end{equation}
The kinetic term supplies $\nabla_\mu H^{\mu\nu}$ after integration by parts, while the two copies of $B_\mu$ in $X$ supply the factor $2W$. The electromagnetic Bianchi identity gives $\nabla_\mu\widetilde F^{\mu\nu}=0$.

At fixed $F_{\mu\nu}$, the density $\sqrt{-g}\,\cJ$ is independent of the metric. The parity odd stress comes entirely from $X$ and is $T^{\rm odd}_{\mu\nu}=\Theta_X\cJ B_\mu B_\nu/2$. Together with the potential, it gives
\begin{equation} G_{\mu\nu}=\kappa\left(T^F_{\mu\nu}+T^H_{\mu\nu}-Vg_{\mu\nu}+2WB_\mu B_\nu\right)+\xi\cK_{\mu\nu},\label{eq:metric_eq}\end{equation}
where $T^Y_{\mu\nu}=Y_{\mu\alpha}Y_\nu{}^\alpha-g_{\mu\nu}Y_{\alpha\beta}Y^{\alpha\beta}/4$ for $Y=F,H$. The nonminimal contribution is
\begin{equation} \begin{split} \cK_{\mu\nu}={}&\frac12g_{\mu\nu}B^\alpha B^\beta R_{\alpha\beta}-B_\mu B^\alpha R_{\alpha\nu}-B_\nu B^\alpha R_{\alpha\mu}\\ &+\frac12\nabla_\alpha\nabla_\mu(B^\alpha B_\nu)+\frac12\nabla_\alpha\nabla_\nu(B^\alpha B_\mu)-\frac12\nabla^\alpha\nabla_\alpha(B_\mu B_\nu)-\frac12g_{\mu\nu}\nabla_\alpha\nabla_\beta(B^\alpha B^\beta). \end{split}\label{eq:K}\end{equation}
Equations~\eqref{eq:vector_eqs} and \eqref{eq:metric_eq} keep the norm response and the curvature response explicit. We use xAct and xTras to derive these equations from Eq.~\eqref{eq:action}, including the metric dependence of the volume tensor and the norm \cite{MartinGarcia2008,Brizuela2009,Nutma2014}. Expanding the Einstein tensor into its Ricci form gives exact equality between the direct metric variation and Eqs.~\eqref{eq:metric_eq} and \eqref{eq:K}.

\subsection{Relation to a direct bumblebee Chern--Simons coefficient}
The direct identification of the electromagnetic coefficient with $B_\mu$ defines another interaction, $S_{\rm dir}=\gamma\int B\wedge A\wedge F/2$. Under $A\mapsto A+\dd\alpha$, its bulk variation is $\delta_\alpha S_{\rm dir}=\gamma\int\alpha H\wedge F/2$. A closed coefficient, $H=0$, makes this term gauge invariant for arbitrary electromagnetic fields. Imposing that condition at the action level changes the independent field content; imposing it on one solution specifies a solution sector. Dynamical two vector Chern--Simons models have also been considered in cosmology \cite{HaghaniHarkoShahidi2017}.

For the direct interaction, the electromagnetic equation is $\nabla_\mu F^{\mu\nu}+\gamma B_\mu\widetilde F^{\mu\nu}+\gamma A_\mu\widetilde H^{\nu\mu}/2=0$, and the bumblebee equation gains $\gamma A_\mu\widetilde F^{\nu\mu}/2$. Its metric stress vanishes when the independent variables are the two covectors. These terms differ from the norm response in Eqs.~\eqref{eq:vector_eqs} and \eqref{eq:metric_eq}.

A closed stationary spherical coefficient has the form $k=a\,\dd t+c_k(r)\dd r$. With a magnetic monopole $P$, its radial Maxwell equation gives $aP=0$. Thus an active static spherical monopole selects a radial, spacelike coefficient outside the horizon. Timelike and nonzero null coefficients remain compatible with the purely electric background, where the Chern--Simons term is inactive in the background Maxwell equation. Their propagation properties depend on the corresponding electromagnetic theory \cite{AdamKlinkhamer2001,KantKlinkhamer2005,HaritonLehnert2007,Lehnert2010,Belich2003}. The norm generated construction in Eq.~\eqref{eq:action} instead gives a spacelike exterior coefficient for each of the three bumblebee vacuum norms.

\section{Independent spherical equations}\label{sec:radial}
\subsection{Metric functions, field strengths, and electric flux}
We begin with independent metric functions,
\begin{equation} \dd s^2=-A(r)\dd t^2+\frac{h(r)}{A(r)}\dd r^2+r^2\dd\Omega^2.\label{eq:ansatz}\end{equation}
The invariant covector is $B=U(r)\dd t+Z(r)\dd r$, and the electromagnetic two form is $F=E(r)\dd t\wedge\dd r+P\sin\theta\,\dd\theta\wedge\dd\phi$. The Bianchi identity fixes the magnetic charge $P$ to be constant. We use $E=F_{tr}=-A_t'$; the local electric amplitude measured by a static orthonormal observer is $e=E/\sqrt h$. The norm and the integrated temporal Maxwell equation give
\begin{equation} X=-\frac{U^2}{A}+\frac{A}{h}Z^2,\qquad Q=\frac{r^2E}{\sqrt h}-P\Theta(X).\label{eq:first_integrals}\end{equation}
Here $Q$ is the electric displacement flux divided by $4\pi$. The full magnetic flux is $4\pi P$; the electromagnetic work terms below use this normalization. The other useful relations are $H_{tr}=-U'$ and $\cJ=4PE/(r^2\sqrt h)$. We choose $\Theta(s)=0$, so $Q$ also equals the asymptotic electric Coulomb amplitude.

The radial and temporal bumblebee equations obtained from Eq.~\eqref{eq:vector_eqs} read
\begin{equation} \begin{aligned} \left(\frac{\xi}{\kappa}R^r{}_r-2W\right)\frac{AZ}{h}&=0,\\ \left(\frac{r^2U'}{\sqrt h}\right)'&=\frac{r^2\sqrt h\,U}{A}\left(2W-\frac{\xi}{\kappa}R^t{}_t\right). \end{aligned}\label{eq:spherical_vector}\end{equation}
Equation~\eqref{eq:spherical_vector} separates the mixed vector sector, $Z\ne0$, from a purely temporal field. It also shows why a closed vector and a vector with field strength hair obey different temporal equations.

\subsection{The closed mixed sector at nonzero curvature coupling}
For the principal exact solution, take $U=q\ne0$, $Z\ne0$, and $\xi\ne0$. Then $H_{\mu\nu}=0$. The two relations in Eq.~\eqref{eq:spherical_vector} give $2\kappa W=\xi R^t{}_t=\xi R^r{}_r$. For the metric~\eqref{eq:ansatz},
\begin{equation} R^t{}_t=-\frac{A''}{2h}-\frac{A'}{hr}+\frac{A'h'}{4h^2},\qquad R^r{}_r-R^t{}_t=\frac{Ah'}{rh^2}.\label{eq:ricci_difference}\end{equation}
Their equality fixes $h'=0$ in a static exterior. The constant metric product is therefore derived from the vector equations.

A radial action supplies a compact second route to the remaining equations. After angular integration and integration by parts, its density multiplied by $2\kappa$ is
\begin{equation} \begin{split} \mathcal L_r={}&2\sqrt h-\frac{2(A+rA')}{\sqrt h}+\frac{r[(2+\xi X)A+\xi q^2]h'}{h^{3/2}}+\frac{\xi r^2X'A'}{2\sqrt h}\\ &-2\kappa r^2\sqrt h\,V+\frac{\kappa r^2E^2}{\sqrt h}-\frac{\kappa\sqrt h\,P^2}{r^2}-2\kappa\Theta PE. \end{split}\label{eq:radialaction}\end{equation}
During variation, $E$ is the derivative of the electromagnetic potential. The independent covariant equations have already been derived; varying $A$, $h$, and $X$ in Eq.~\eqref{eq:radialaction} gives their closed sector combinations. In particular, the $A$ variation gives
\begin{equation} \left[r(1+\xi X)+\frac{\xi r^2X'}4\right]h'-\frac{\xi h}{2}(r^2X')'=0.\label{eq:norm_reduction}\end{equation}
Using $h'=0$ from Eq.~\eqref{eq:ricci_difference}, Eq.~\eqref{eq:norm_reduction} integrates as $r^2X'=-c$. Thus
\begin{equation} h=C,\qquad X=s+\frac cr.\label{eq:nonminimalnorm}\end{equation}
The constant $c$ is the norm amplitude. This radial profile is an output of the field equations.

For the inverse radius class constructed below, $V=O(r^{-5})$ and $\Theta\to0$ at infinity. The constant part of the metric equation, with $A\to1$, fixes $C=1+\xi(s+q^2)$. Define $L=1+\xi s$ and $a_1=\xi c$, so $C=L+\xi q^2$. The two remaining independent equations become
\begin{equation} \begin{aligned} (Lr+3a_1/4)A'+LA&=L-\kappa Cr^2V-\frac{\kappa C}{2r^2}\left[P^2+(Q+P\Theta)^2\right],\\ V_X+\frac{P\Theta_X(Q+P\Theta)}{r^4}&=-\frac{\xi}{4\kappa C}\left(A''+\frac{2A'}r\right). \end{aligned}\label{eq:nonminimalmaster}\end{equation}
The Maxwell first integral~\eqref{eq:first_integrals} supplies $E=\sqrt C(Q+P\Theta)/r^2$. Equations~\eqref{eq:nonminimalnorm} and \eqref{eq:nonminimalmaster} determine the norm, metric, electromagnetic field, and potential together.

\section{Exact dyonic black holes with nonminimal coupling}\label{sec:nonminimal}
\subsection{Eliminating the potential}
Choose the nonlinear coefficient $\Theta(X)=\eta(X-s)^2$, with $\eta\ne0$, and put $\delta=\eta Pc^2$. Equation~\eqref{eq:nonminimalnorm} gives $\Theta=\eta c^2/r^2$, while the electric field is $E=\sqrt C(Q+\delta/r^2)/r^2$. Solving the first relation in Eq.~\eqref{eq:nonminimalmaster} for the potential gives
\begin{equation} V(r)=\frac{L(1-A-rA')-3a_1A'/4}{\kappa Cr^2}-\frac{P^2+(Q+\delta/r^2)^2}{2r^4}.\label{eq:reconstruct_potential}\end{equation}
Since $X'= -c/r^2$, its norm derivative is $V_X=-r^2V'/c$. Differentiating Eq.~\eqref{eq:reconstruct_potential} and inserting this derivative in the second relation of Eq.~\eqref{eq:nonminimalmaster} eliminates $V$. The lapse obeys the linear equation
\begin{equation} r(r+\ell)A''-\ell A'-2A+2=\frac{\alpha}{r^2}+\frac{\beta}{r^4}+\frac{\gamma}{r^6},\label{eq:metric_ode}\end{equation}
where $\ell=a_1/L$, $\alpha=2\kappa C(P^2+Q^2)/L$, $\beta=4\kappa CQ\delta/L$, and $\gamma=2\kappa C\delta^2/L$. In this manner, the vector equation determines a linear metric problem, and Eq.~\eqref{eq:reconstruct_potential} reconstructs the supporting potential.

\subsection{Matching the radial powers and selecting the vacuum}
We construct a finite inverse power sector with $A=1+\sum_{j=1}^{5}z_jr^{-j}$. It includes the Coulomb type lapse term and the inverse third power. The homogeneous operator in Eq.~\eqref{eq:metric_ode} acts on $r^{-j}$ as $(j+2)(j-1)r^{-j}+\ell j(j+2)r^{-j-1}$. Equating its powers gives
\begin{equation} \begin{aligned} 4z_2+3\ell z_1&=\alpha,&10z_3+8\ell z_2&=0,\\ 18z_4+15\ell z_3&=\beta,&28z_5+24\ell z_4&=0,\\ 35\ell z_5&=\gamma.&& \end{aligned}\label{eq:matching}\end{equation}
The last two relations fix $z_5=2\kappa C\delta^2/(35a_1)$ and $z_4=-\kappa C\delta^2L/(15a_1^2)$. Backward substitution gives $z_3=2\kappa C\delta(3\delta L^2+10a_1^2Q)/(75a_1^3)$ and $z_2=-\kappa C\delta L(3\delta L^2+10a_1^2Q)/(30a_1^4)$. The first relation determines $z_1$.

Substituting this general metric in Eq.~\eqref{eq:reconstruct_potential} cancels the coefficient at $r^{-4}$ by $4Lz_2+3a_1z_1=2\kappa C(P^2+Q^2)$. The reconstructed potential begins at $r^{-5}$ and has the form $V=\sum_{j=5}^{8}v_jr^{-j}$. Its coefficients are
\begin{equation} \begin{aligned} v_5&=\frac{2Lz_3+3a_1z_2/2}{\kappa C}=-\frac{a_1z_2}{10\kappa C},&v_7&=\frac{4Lz_5+3a_1z_4}{\kappa C},\\ v_6&=\frac{3Lz_4+9a_1z_3/4}{\kappa C}-Q\delta,&v_8&=\frac{15a_1z_5}{4\kappa C}-\frac{\delta^2}{2}. \end{aligned}\label{eq:potential_coefficients}\end{equation}
The identity for $v_5$ uses the second relation in Eq.~\eqref{eq:matching}. Explicitly, $v_5=\delta L(3\delta L^2+10a_1^2Q)/(300a_1^3)$. Since $X-s=c/r$, this term gives an odd fifth power near the vacuum. A local minimum at $X=s$ selects $v_5=0$. For the active solution with $a_1L\delta\ne0$, Eq.~\eqref{eq:potential_coefficients} then sets $z_2=0$ and $z_3=0$, fixing $Q=-3\delta L^2/(10a_1^2)$.

The potential condition therefore determines the disappearance of the inverse second and third lapse powers. The remaining coefficients give $z_1=-2M$, with $M=-\kappa C(P^2+Q^2)/(3a_1)$. Moreover, Eq.~\eqref{eq:potential_coefficients} gives $v_6=\delta^2L^2/(10a_1^2)$, $v_7=\delta^2L/(35a_1)$, and $v_8=-2\delta^2/7$. The leading sixth power is positive for the parameter domain used below.

\subsection{The reconstructed theory and its secondary parameters}
Replacing $r$ by $c/(X-s)$ expresses the potential as a function in the action:
\begin{equation} V(X)=\upsilon\left[\frac{L^2}{10\xi^2}(X-s)^6+\frac{L}{35\xi}(X-s)^7-\frac27(X-s)^8\right],\qquad \Theta(X)=\eta(X-s)^2.\label{eq:nonminimal_model}\end{equation}
Here $\xi$, $\eta$, $s$, and $\upsilon>0$ are fixed theory parameters, and $L=1+\xi s$. The normalization $\upsilon=\eta^2P^2/c^4$ becomes a relation among integration constants of that fixed theory:
\begin{equation} P^2=\frac{\upsilon c^4}{\eta^2},\qquad Q=-\frac{3\eta PL^2}{10\xi^2},\qquad M=-\frac{\kappa C(P^2+Q^2)}{3\xi c}.\label{eq:secondary_parameters}\end{equation}
The independent solution data are $c$, $q$, and the magnetic sign, subject to reality and horizon conditions. Equation~\eqref{eq:secondary_parameters} fixes the mass and the two electromagnetic charges from those data. The potential coefficients in Eq.~\eqref{eq:nonminimal_model} are common to all members with the same theory parameters.

\subsection{Direct integration in the fixed theory}
The fixed action also determines the radial powers directly. Keep the theory parameters in Eq.~\eqref{eq:nonminimal_model} fixed and consider the closed mixed sector with $q\ne0$, $\xi\eta cL\ne0$, $C>0$, and $A\to1$. Substitution of $X=s+c/r$ into the norm equation in Eq.~\eqref{eq:nonminimalmaster} gives
\begin{equation} A''+\frac{2A'}r=-\frac{4\kappa C}{\xi}\left(\frac{\mathcal S_5}{r^5}+\frac{\mathcal S_6}{r^6}+\frac{\mathcal S_7}{r^7}\right),\label{eq:fixed_theory_norm_source}\end{equation}
where $\mathcal S_5=3\upsilon L^2c^5/(5\xi^2)+2\eta cPQ$, $\mathcal S_6=\upsilon Lc^6/(5\xi)$, and $\mathcal S_7=-16\upsilon c^7/7+2\eta^2P^2c^3$. Integrating Eq.~\eqref{eq:fixed_theory_norm_source} twice gives the general asymptotically normalized solution
\begin{equation} A=1+\frac{z_1}r-\frac{2\kappa C\mathcal S_5}{3\xi r^3}-\frac{\kappa C\mathcal S_6}{3\xi r^4}-\frac{\kappa C\mathcal S_7}{5\xi r^5}.\label{eq:fixed_theory_integrated_metric}\end{equation}
Inserting Eq.~\eqref{eq:fixed_theory_integrated_metric} into the metric equation, the coefficients at $r^{-3}$, $r^{-5}$, and $r^{-2}$ give $\mathcal S_5=0$, $P^2=\upsilon c^4/\eta^2$, and $z_1=2\kappa C(P^2+Q^2)/(3\xi c)$. These relations reproduce Eq.~\eqref{eq:secondary_parameters}, and all remaining powers vanish. In this manner, Eq.~\eqref{eq:nonminimal_metric} gives the complete asymptotically normalized metric in this closed mixed sector of the fixed theory, on connected static intervals with a real vector and $Z\ne0$.

\subsection{Complete metric and matter fields}
Using the coefficients obtained from Eq.~\eqref{eq:matching}, the exact geometry is
\begin{equation} \begin{aligned} \dd s^2&=-f_\xi(r)\dd t^2+\frac{C}{f_\xi(r)}\dd r^2+r^2\dd\Omega^2,\\ f_\xi(r)&=1-\frac{2M}{r}-\frac{\kappa C\eta^2P^2c^2L}{15\xi^2r^4}+\frac{2\kappa C\eta^2P^2c^3}{35\xi r^5}. \end{aligned}\label{eq:nonminimal_metric}\end{equation}
The norm is $X=s+c/r$, and the accompanying fields are
\begin{equation} \begin{aligned} B&=q\,\dd t+\varepsilon\frac{\sqrt C\sqrt{q^2+f_\xi(s+c/r)}}{f_\xi}\dd r,\\ F&=\frac{\sqrt C}{r^2}\left(Q+\frac{\eta Pc^2}{r^2}\right)\dd t\wedge\dd r+P\sin\theta\,\dd\theta\wedge\dd\phi. \end{aligned}\label{eq:nonminimal_fields}\end{equation}
The sign $\varepsilon$ is selected by the future horizon extension. A temporal potential is $A_t=\sqrt C[Q/r+\eta Pc^2/(3r^3)]$. For the magnetic part, regular patches are $A_N=P(1-\cos\theta)\dd\phi$ and $A_S=-P(1+\cos\theta)\dd\phi$. These potentials reproduce the globally defined electromagnetic two form.

Although $H_{\mu\nu}=0$, the nonminimal tensor~\eqref{eq:K} is active. The norm gradient and the covariant derivatives of the vector enter the metric equations. Furthermore, $k=-2\eta c^2\dd r/r^3$ and $\cJ=4P(Q+\eta Pc^2/r^2)/r^4$ give a nonzero Chern--Simons response. Direct substitution of Eqs.~\eqref{eq:nonminimal_metric}, \eqref{eq:nonminimal_fields}, and \eqref{eq:secondary_parameters} into the full tensor equations gives zero for all sixteen metric components, eight covector equations, and the norm residual. The independent component calculation includes every second covariant derivative in $\cK_{\mu\nu}$. This constructs an exact active dyonic black hole sector with a dynamical norm and a definite supporting action.

\section{Lorentz violating geometry and causal vacua}\label{sec:LV}
\subsection{Preferred vector amplitudes and curvature}
The asymptotic orthonormal vector components of Eq.~\eqref{eq:nonminimal_fields} are $B_{\hat t}\to q$ and $B_{\hat r}^2\to q^2+s$. Accordingly, the radial deformation has the direct interpretation
\begin{equation} C-1=\xi(q^2+s)=\xi B_{\hat r,\infty}^{\,2},\qquad L-1=\xi s.\label{eq:LV_amplitudes}\end{equation}
For $\xi>0$ and a real asymptotic vector, Eq.~\eqref{eq:LV_amplitudes} gives $C\geq1$. The norm and the temporal amplitude determine distinct parts of this response. A nonzero null vacuum has $C=1+\xi q^2>1$, whereas a timelike vacuum can have $C=1$.

At leading order, the proper radial distance is $\varrho\sim\sqrt C\,r$, and the spatial metric approaches $\dd\varrho^2+\varrho^2\dd\Omega^2/C$. A large sphere therefore has asymptotic solid angle $\Omega_\infty=4\pi/C$ and deficit $\Delta\Omega=4\pi(1-C^{-1})$. Since $r$ is the areal radius, this deformation changes the relation between area and proper radial distance. The exact Ricci scalar of Eq.~\eqref{eq:nonminimal_metric} is
\begin{equation} R=\frac{2(C-1)}{Cr^2}-\frac{6z_4}{Cr^6}-\frac{12z_5}{Cr^7}.\label{eq:LV_curvature}\end{equation}
Equation~\eqref{eq:LV_curvature} distinguishes the asymptotic contribution from the curvature carried by the inverse fourth and fifth lapse powers.

The electromagnetic field also separates these effects. Its orthonormal components are $\mathcal E_{\hat r}=Q/r^2+\delta/r^4$ and $\mathcal B_{\hat r}=P/r^2$. Both Coulomb amplitudes remain nonzero, while the lapse in Eq.~\eqref{eq:nonminimal_metric} has $z_2=z_3=0$. The cancellation follows from the local vacuum condition in Eq.~\eqref{eq:potential_coefficients}. The vector curvature response places the charge dependence in the secondary mass and in $z_4$ and $z_5$. This combination of active electromagnetic fields, a varying norm, and higher inverse powers in the lapse is the geometric contribution of the constructed nonminimal solution.

The norm equation gives a useful local stress identity,
\begin{equation} W=\frac{\xi}{\kappa C}\left(\frac{3\mathcal A_4}{r^6}+\frac{5\mathcal A_5}{r^7}\right),\qquad \mathcal A_4=-z_4,\quad\mathcal A_5=-z_5.\label{eq:nonminimal_norm_stress}\end{equation}
For $\xi>0$, $c<0$, and $L>0$, Eq.~\eqref{eq:nonminimal_norm_stress} is positive. In this positive coupling domain, the noncurvature stress has null contraction $T^F_{\mu\nu}n^\mu n^\nu+2W(B_\mu n^\mu)^2\geq0$ for every metric null vector. Moving the vector curvature response into an effective Einstein source gives $\rho_{\rm eff}=[(C-1)/r^2-3\mathcal A_4/r^6-4\mathcal A_5/r^7]/(\kappa C)$ and $p_{r,\rm eff}=-\rho_{\rm eff}$. The asymptotically flat member with $C=1$ has a negative effective density, with the nonnegative electromagnetic null contribution and the curvature contribution explicitly separated. The enlarged metric horizon thus carries a definite response of the nonminimal interaction.

\subsection{Variations within one fixed theory}
At fixed $\xi,\eta,\upsilon,s$, the solution relations~\eqref{eq:secondary_parameters} give $M=-\kappa C\upsilon c^3[\eta^{-2}+9L^4/(100\xi^4)]/(3\xi)$, $z_4=-\kappa C\upsilon c^6L/(15\xi^2)$, and $z_5=2\kappa C\upsilon c^7/(35\xi)$. Thus varying the norm amplitude $c$ changes the mass and charges together. Changing $s$ also changes the potential in Eq.~\eqref{eq:nonminimal_model}; the three signs of $s$ specify the corresponding vacuum prescriptions.

A direct geometric comparison is available at fixed theory parameters and fixed $c$. The charges remain fixed while $q$ changes $C$, and $M$, $-z_4$, and $-z_5$ are all proportional to $C$. Write $f_\xi=1-C\,\mathfrak h(r)$, where $\mathfrak h=b_1/r+b_4/r^4+b_5/r^5$ has positive coefficients independent of $q$ in the sign domain stated below. Its outer root obeys $\mathfrak h(r_h)=1/C$, giving
\begin{equation} \left.\frac{\dd r_h}{\dd q}\right|_{\xi,\eta,\upsilon,s,c}=\frac{2\xi q}{C f_\xi'(r_h)}>0\qquad(\xi>0,\ q>0).\label{eq:LV_horizon_response}\end{equation}
Equation~\eqref{eq:LV_horizon_response} quantifies a preferred vector effect within one action and at fixed electromagnetic charges. The mass coefficient changes according to Eq.~\eqref{eq:secondary_parameters} during this variation. Changing $q$ also changes the asymptotic vector source and $C$; the fixed boundary energy in Eq.~\eqref{eq:fixed_boundary_energy} refers to its stated ensemble.

The exact nonminimal family is defined at nonzero $\xi$ and $\eta$, with the charge relations of Eq.~\eqref{eq:secondary_parameters}. Its fixed action coefficients contain inverse powers of $\xi$. The minimal quadratic family developed in Section~\ref{sec:minimal} is a separate exact sector of the general action. At fixed theory parameters, the algebraic limit $c\to0$ gives $P,Q,M\to0$ and the spherical bumblebee vacuum with radial coefficient $C$. Each physical parameter domain also obeys its vector reality conditions. In the $\xi>0$ flat timelike family, the condition $2Mb^2+c\geq0$, together with $M\propto|c|^3$, sets a nonzero lower magnitude for admissible $|c|$. The neutral vacuum supplies the corresponding separate endpoint solution.

\subsection{Causal norms and a smooth future horizon}
The three asymptotic vacuum prescriptions for the nonminimal fields are given in Table~\ref{tab:vev}. Their local causal character follows from $X(r)$ itself. For $c<0$ and $s\leq0$, the vector is timelike at every finite positive radius. In particular, the $s=0$ solution approaches a nonzero null vector at infinity. For $s>0$, a local causal transition occurs at $r_c=-c/s$ when that radius lies in the physical region. The exterior is entirely spacelike when $r_h>r_c$.

\begin{table}[ht]\centering\setlength{\tabcolsep}{7pt}\renewcommand{\arraystretch}{1.12}\caption{Vacuum prescriptions of the nonminimal active solution. Each row uses its corresponding fixed potential~\eqref{eq:nonminimal_model}. The reality condition also restricts the temporal amplitude $q$.}\label{tab:vev}\begin{tabular}{llll}\toprule Vacuum & $s$ & $X(r)$ & $C$\\ \midrule Timelike & $-b^2$ & $-b^2+c/r$ & $1+\xi(q^2-b^2)$\\ Null & $0$ & $c/r$ & $1+\xi q^2$\\ Spacelike & $b^2$ & $b^2+c/r$ & $1+\xi(q^2+b^2)$\\ \bottomrule\end{tabular}\end{table}

The timelike prescription has $L=1-\xi b^2>0$, while the spacelike and null choices have $L>0$ for $\xi>0$. At infinity, reality requires $q^2+s\geq0$. This spherical configuration specifies a radial preferred direction when its asymptotic spatial component is nonzero. It connects to the causal vacuum and gradient vector constructions studied in metric bumblebee theory \cite{BertolamiParamos2005,Casana2018,PoulisSoares2022,XuLiangShao2023,LiZhuTimelike2026,LiuNull2026,ZhuLiClassification2026}.

For $q>0$, introduce the ingoing coordinate $\dd v=\dd t+\sqrt C\,\dd r/f_\xi$. Selecting $\varepsilon=1$ in Eq.~\eqref{eq:nonminimal_fields} and rationalizing its radial component gives
\begin{equation} B=q\,\dd v+\frac{\sqrt C\,X}{\sqrt{q^2+f_\xi X}+q}\dd r.\label{eq:regular_nonminimal}\end{equation}
At a horizon, Eq.~\eqref{eq:regular_nonminimal} has the finite limit $B_h=q\,\dd v+\sqrt C\,X_h\dd r/(2q)$. The static radial pole is thus removed in a regular chart. The same expression remains smooth at $X=0$ as long as the square root is real. Independently, the Chern--Simons coefficient has $k^2=4\eta^2c^4f_\xi/(Cr^6)>0$ outside the horizon. Its spacelike exterior character accompanies all three bumblebee vacuum prescriptions. The coefficient tends to zero at infinity while the bumblebee VEV remains nonzero.

Moreover, the horizon generator $\chi=\partial_t$ obeys $\chi^\mu B_\mu=q$. Its nonzero value specifies the bifurcation regularity class of the physical vector: a smooth one form on a regular bifurcation surface has zero contraction with the vanishing Killing vector. This distinction enters the covariant phase space interpretation of nonminimal vector fields \cite{IyerWald1994,An2024Thermodynamics,LiuWuWeiLiu2026Entropy}.

\subsection{An asymptotically flat timelike solution}
Put $y=X-s$ and $z=\xi y/L$. The reconstructed potential has second derivative $V_{XX}=\upsilon y^4L^2[3+6z/5-16z^2]/\xi^2$. For $c<0$, the following conditions provide a real exterior vector and a locally convex exterior potential:
\begin{equation} q^2+\min\{0,s+c/r_h\}>0,\qquad \frac{|\xi c|}{Lr_h}<\frac{\sqrt{1209}-3}{80}.\label{eq:exterior_domain}\end{equation}
The first condition follows from $0<f_\xi<1$ and $X\geq s+c/r_h$ outside the unique horizon. The second condition keeps $V_{XX}>0$ at finite exterior radius and $V>0$ up to the asymptotic minimum. The vacuum is a degenerate local minimum: $V^{(j)}(s)=0$ for $j=1,\ldots,5$, while $V^{(6)}(s)=72\upsilon L^2/\xi^2>0$. Its first restoring contribution is sixth order in $X-s$. At large norm displacement, $V\sim-2\upsilon(X-s)^8/7$, so the polynomial action describes a local vacuum sector. The exterior bounds select its finite convex norm interval; the coupled quadratic derivative operator supplies the kinetic and propagation criteria.

Equation~\eqref{eq:exterior_domain} is a sufficient domain. A further exact possibility is the timelike choice $s=-b^2$, $q=b$, for which $C=1$. The coefficients $\mathcal A_4$ and $\mathcal A_5$ defined in Eq.~\eqref{eq:nonminimal_norm_stress} are positive in this domain. In this case the square root in Eq.~\eqref{eq:nonminimal_fields} has the exact expansion
\begin{equation} q^2+f_\xi X=\frac{2Mb^2+c}{r}-\frac{2Mc}{r^2}+\frac{b^2\mathcal A_4}{r^4}+\frac{b^2\mathcal A_5-c\mathcal A_4}{r^5}-\frac{c\mathcal A_5}{r^6}.\label{eq:flat_reality}\end{equation}
For $c<0$ and $2Mb^2+c\geq0$, every coefficient on the right is nonnegative and the last four are positive. Equation~\eqref{eq:flat_reality} proves a real vector for every $r>0$ and a smooth future horizon through Eq.~\eqref{eq:regular_nonminimal}.

This timelike family is asymptotically flat and keeps the active corrections in Eq.~\eqref{eq:nonminimal_metric}. In Eq.~\eqref{eq:LV_curvature}, $C=1$ removes the asymptotic conical term while leaving the inverse sixth and seventh curvature terms. The preferred vector curvature response therefore persists when the asymptotic solid angle is exactly $4\pi$.

\subsection{A complementary sign domain}
The positive $M$ horizon construction extends to $\xi c<0$, $L>0$, and $C>0$, since these conditions give $M>0$, $\mathcal A_4>0$, and $\mathcal A_5>0$. In particular, $\xi<0$ and $c>0$ provide a complementary family of real exteriors. Asymptotic reality, $q^2+s\geq0$, gives $0<C\leq1$ in this sector. The conical geometries have solid angle $4\pi/C\geq4\pi$, while the timelike choice $s=-q^2$ gives $C=1$.

For $q>0$ and $r>r_h$, the norm profile has the useful identity
\begin{equation} q^2+f_\xi X=(1-f_\xi)q^2+f_\xi(q^2+s)+\frac{c f_\xi}{r}>0.\label{eq:negative_xi_reality}\end{equation}
Every term in Eq.~\eqref{eq:negative_xi_reality} is nonnegative, and the first and last terms are positive at finite exterior radius. Thus asymptotic reality determines a real vector throughout the exterior. Its $s=0$ member has a spacelike local norm at finite radius and approaches a nonzero null vacuum at infinity. Equation~\eqref{eq:regular_nonminimal} supplies its smooth future horizon extension. The second inequality in Eq.~\eqref{eq:exterior_domain} controls local convexity in this sector because $\xi c/(Lr)<0$.

The numerical values below use a reference length $\ell_0$, with $\kappa/\ell_0^2=\eta/\ell_0^4=\upsilon/\ell_0^{12}=1$, $\xi/\ell_0^2=-1$, $c\ell_0=4$, and $q\ell_0=1/2$. Table~\ref{tab:negative_xi_examples} lists $s\ell_0^2$, $M/\ell_0$, and $r_h/\ell_0$, with $P=16$; the electric charges are $Q=-7.5,-4.8,-2.7$ in the displayed order. Each row satisfies the exterior convexity condition. These statements concern the exterior and its future horizon neighborhood. Since $q^2+f_\xi X\sim-\mathcal A_5c/r^6$ near the origin, the largest interior zero of the radicand defines the inner boundary of the connected real vector domain.

\begin{table}[ht]\centering\setlength{\tabcolsep}{7pt}\renewcommand{\arraystretch}{1.12}\caption{Complementary sign domain in the dimensionless units stated in the text. The fields have real exteriors and smooth future metric horizon extensions.}\label{tab:negative_xi_examples}\begin{tabular}{lllll}\toprule Vacuum & $s$ & $C$ & $M$ & $r_h$\\ \midrule Timelike & $-1/4$ & $1$ & $26.020833$ & $52.044216$\\ Null & $0$ & $3/4$ & $17.440000$ & $34.885298$\\ Spacelike & $1/4$ & $1/2$ & $10.970417$ & $21.952528$\\ \bottomrule\end{tabular}\end{table}

\section{Metric horizons and propagation surfaces}\label{sec:horizons}
\subsection{A unique metric horizon and its surface gravity}
Take $\xi c<0$, $L>0$, $C>0$, and $P\ne0$. Then $M>0$, and the lapse in Eq.~\eqref{eq:nonminimal_metric} is $f_\xi=1-2M/r-\mathcal A_4/r^4-\mathcal A_5/r^5$, with $\mathcal A_4,\mathcal A_5>0$. Its derivative is $f_\xi'=2M/r^2+4\mathcal A_4/r^5+5\mathcal A_5/r^6>0$. The lapse rises from negative infinity at the origin to one at infinity and has exactly one positive simple root. This horizon is the unique positive solution of
\begin{equation} r_h^5-2Mr_h^4-\mathcal A_4r_h-\mathcal A_5=0.\label{eq:nonminimal_horizon}\end{equation}
Equation~\eqref{eq:nonminimal_horizon} gives $r_h>2M$. For the mixed configurations with $q>0$, the regular chart~\eqref{eq:regular_nonminimal} extends both the metric and vector through this future horizon, while the electromagnetic invariants and the norm remain finite there.

The time coordinate is normalized by $g_{tt}\to-1$. The resulting surface gravity gives
\begin{equation} T_g=\frac{f_\xi'(r_h)}{4\pi\sqrt C}=\frac{1}{4\pi\sqrt C}\left(\frac{2M}{r_h^2}+\frac{4\mathcal A_4}{r_h^5}+\frac{5\mathcal A_5}{r_h^6}\right).\label{eq:nonminimal_temperature}\end{equation}
The factor $C^{-1/2}$ in Eq.~\eqref{eq:nonminimal_temperature} follows from the radial metric coefficient. The parameters in the derivative also depend on $C$ through Eq.~\eqref{eq:secondary_parameters}. The coefficient $M$ sets the leading metric potential. The conserved energy of the full action also includes its vector curvature boundary response.

\subsection{Radial tensor characteristics}
The temperature in Eq.~\eqref{eq:nonminimal_temperature} is the metric surface gravity temperature, with the time normalization fixed at infinity. It gives the local Hawking scale for fields with the metric cone. The Lorentz violating curvature interaction also determines the propagation of tensor disturbances. For a local orthonormal radial background $B=b_0\,\dd\tau+b_z\,\dd z$, direct expansion of the action gives the transverse tensor principal density
\begin{equation} \mathcal L_T^{(2)}=\frac{(1-\xi b_0^2)(\partial_\tau h_T)^2+2\xi b_0b_z(\partial_\tau h_T)(\partial_z h_T)-(1+\xi b_z^2)(\partial_z h_T)^2}{4\kappa}.\label{eq:radial_tensor_action}\end{equation}
Here $b_0=q/\sqrt{f_\xi}$ and $b_z=\sqrt{q^2+f_\xi X}/\sqrt{f_\xi}$ in the static exterior, with the future sign selected in Eq.~\eqref{eq:regular_nonminimal}. Equation~\eqref{eq:radial_tensor_action} gives the radial tensor principal inverse metric $\mathcal G_T^{\mu\nu}=g^{\mu\nu}+\xi B^\mu B^\nu$, with related flat vacuum propagation discussed in Ref.~\cite{LiangXuLuShao2022Polarizations}. Put $K=1+\xi X$. Its spherical radial component is
\begin{equation} \mathcal G_T^{rr}=\frac{f_\xi K+\xi q^2}{C},\qquad \left.\mathcal G_T^{rr}\right|_{r_h}=\frac{\xi q^2}{C}.\label{eq:radial_tensor_characteristic}\end{equation}
Equation~\eqref{eq:radial_tensor_characteristic} identifies distinct metric and tensor characteristic surfaces. In the domain $K>0$, the stationary radial tensor surfaces satisfy $f_\xi K+\xi q^2=0$. For the $\xi>0$ flat example in Table~\ref{tab:examples}, they occur at $r/\ell_0\simeq12.4279952424$ and $r/\ell_0\simeq4.4448913623$, inside the metric horizon at $r_h/\ell_0\simeq18.5193793290$. Both radii lie above the tensor determinant degeneracy at $r/\ell_0=4$. These radii describe the radial tensor sector; the remaining coupled principal equations determine the other propagation modes.

For the timelike solutions with $K>0$, the closed vector supplies a regular local time through $\dd T=B/q$. Its gradient has norms $X/q^2<0$ for the metric and $XK/q^2<0$ for the tensor principal geometry. The two sectors therefore admit a common local time through the future metric horizon.

The negative curvature coupling gives a complementary ordering of the characteristic surfaces. For $\xi<0$, $c>0$, $q\ne0$, and $K(r_h)>0$, the function $K=L+\xi c/r$ increases throughout the metric exterior. The radial tensor characteristic function $\mathcal H_T=f_\xi K+\xi q^2$ satisfies $\mathcal H_T(r_h)=\xi q^2<0$, $\mathcal H_T(\infty)=C>0$, and $\mathcal H_T'=f_\xi'K+f_\xi K'>0$ for $r>r_h$. It therefore has exactly one exterior zero. For the flat example in Table~\ref{tab:negative_xi_examples}, the metric horizon is $r_h/\ell_0\simeq52.0442156496$, while the radial tensor characteristic horizon is $r_T/\ell_0\simeq65.8944695735$. Here $K=5/4-4\ell_0/r>0$ and $X=-1/(4\ell_0^2)+4/(\ell_0r)<0$ throughout the metric exterior. The future metric horizon has the smooth vector extension already displayed, and the tensor sector has its characteristic horizon at a larger areal radius. The coupled principal system determines the remaining mode horizons and their common causal domain.

\subsection{Conserved energy at fixed boundary data}
The conserved energy follows from the surface charge of the displayed action. Hold $q$, $s$, and all theory parameters fixed, so that $C$ is fixed, and choose $A_t(\infty)=0$. Writing $\mathcal L$ for the scalar integrand in the brackets of Eq.~\eqref{eq:action}, the curvature derivative $\mathcal P^{abcd}=\partial\mathcal L/\partial R_{abcd}$ determines the Noether potential and metric symplectic current. On the spherical fields their radial components are
\begin{equation} \begin{aligned} \mathcal Q_\chi^{tr}&=\frac{(1+\xi X/2)f_\xi'-\xi f_\xi X'-2\xi f_\xi X/r-2\xi q^2/r}{2\kappa C},\\ \vartheta_g^r&=-\frac{1+\xi X/2}{2\kappa C}\delta f_\xi'+\frac{\xi X'/4-1/r}{\kappa C}\delta f_\xi. \end{aligned}\label{eq:radial_charge_components}\end{equation}
Equation~\eqref{eq:radial_charge_components} gives $\delta H_\chi^g(r)=4\pi\sqrt C\,r^2(\delta \mathcal Q_\chi^{tr}+\vartheta_g^r)$. Substitution of the exact lapse and norm gives
\begin{equation} \delta H_\chi^\infty=\frac{L\,\delta M-\xi\,\delta c/4}{G\sqrt C},\qquad E_\chi=\frac{LM-\xi c/4}{G\sqrt C}.\label{eq:fixed_boundary_energy}\end{equation}
The reference in Eq.~\eqref{eq:fixed_boundary_energy} assigns zero energy to the neutral solution with the same boundary data. The calculation uses the exact vector and includes the flat timelike case with $B_r=O(r^{-1/2})$. The bumblebee kinetic surface term vanishes because $H_{\mu\nu}=0$, and the electromagnetic work vanishes at infinity in the stated gauge. In addition, defining $\Psi=\sqrt C[P/r+\eta c^2Q/(3r^3)+\eta^2c^4P/(5r^5)]$, substitution of the secondary relations gives the radial identity
\begin{equation} \delta H_\chi^g(r)+4\pi A_t(r)\delta Q+4\pi\Psi(r)\delta P=\delta H_\chi^\infty.\label{eq:radial_charge_identity}\end{equation}
Equation~\eqref{eq:radial_charge_identity} includes the magnetic patch work and verifies the normalization at every radius. The energy in Eq.~\eqref{eq:fixed_boundary_energy} is positive in the stated sign domain. For the positive coupling flat example in Table~\ref{tab:examples}, $GE_\chi/\ell_0=7.692216796875$ and $M/\ell_0=9.2562890625$ in its stated units. Variations of $q$ change the boundary data and also specify their associated work.

The curvature derivative gives the formal Wald expression $S_W^{\mathrm{formal}}=\mathcal A_h(1+\xi X_h/2)/(4G)$. The vector has a smooth future extension with $\chi^\mu B_\mu=q$, so its entropy interpretation follows from the full horizon surface charge after the electromagnetic work and boundary variations have been specified \cite{An2024Thermodynamics,LiuWuWeiLiu2026Entropy}. This connects the varying norm dyon to covariant black hole thermodynamics while preserving the distinct meaning of its metric temperature.

\subsection{The horizon relative to the lapse mass parameter}
The secondary relations also isolate the horizon deformation from the change in $M$. Define $d=-\xi c/L>0$, $\beta=Q^2/(P^2+Q^2)$, and $\chi_h=d/r_h$. Equation~\eqref{eq:secondary_parameters} gives $\mathcal A_4=(20/9)\beta Md^3$ and $\mathcal A_5=(40/21)\beta Md^4$. The metric horizon equation~\eqref{eq:nonminimal_horizon} becomes
\begin{equation} \delta_h\equiv\frac{r_h}{2M}-1=\beta\mathcal F(\chi_h),\qquad \mathcal F(\chi_h)=\frac{10}{9}\chi_h^3+\frac{20}{21}\chi_h^4.\label{eq:normalized_horizon_shift}\end{equation}
Here $M$ is the mass parameter in the normalized lapse. The local convexity condition gives $0<\chi_h<\alpha$, where $\alpha=(\sqrt{1209}-3)/80$. Since $\mathcal F$ increases for positive argument, Eq.~\eqref{eq:normalized_horizon_shift} yields $0<\delta_h<\beta\mathcal F(\alpha)<0.093283$. The normalized horizon shift is thus below $9.33\%$ throughout this convex exterior domain.

At fixed theory parameters and fixed $c$, the charges, $d$, and $\beta$ stay fixed while $M$ varies with $C$. Combining Eqs.~\eqref{eq:LV_horizon_response} and \eqref{eq:secondary_parameters} gives
\begin{equation} \left.\frac{\mathrm d}{\mathrm dq}\left(\frac{r_h}{2M}\right)\right|_{\xi,\eta,\upsilon,s,c}=\frac{\xi q}{MC}\left[\frac{1}{f_\xi'(r_h)}-r_h\right].\label{eq:normalized_q_response}\end{equation}
The horizon identity $r_hf_\xi'(r_h)=1+3\mathcal A_4/r_h^4+4\mathcal A_5/r_h^5>1$ makes Eq.~\eqref{eq:normalized_q_response} negative for $\xi q>0$. Increasing the temporal amplitude in this domain enlarges the areal horizon while reducing its departure from $2M$.

For the asymptotically flat timelike configuration with $\xi>0$, $c<0$, $s=-b^2$, and $q=b$, put $\epsilon=\xi b^2\in(0,1)$. The global vector reality condition $2Mb^2+c\geq0$ becomes $\chi_h[1+\beta\mathcal F(\chi_h)]\leq\epsilon/(1-\epsilon)$. It follows that $\delta_h\leq\beta\mathcal F[\epsilon/(1-\epsilon)]$. At small $\epsilon$, this bound is $\beta[(10/9)\epsilon^3+(30/7)\epsilon^4+O(\epsilon^5)]$. In this timelike family, a small Lorentz violating norm amplitude bounds the normalized metric horizon correction at cubic order.

\subsection{Examples for the three vacuum prescriptions}
The numerical choices use a reference length $\ell_0$, with $\kappa/\ell_0^2=\xi/\ell_0^2=\eta/\ell_0^4=\upsilon/\ell_0^{12}=1$, $c\ell_0=-3$, and radii and $M$ measured in units of $\ell_0$. The table lists $s\ell_0^2$ and $q\ell_0$. The canonical kinetic normalization makes $P$ and $Q$ dimensionless. In the separate minimal quadratic model, $\eta$ instead has dimension $\ell^2$ and $\lambda$ is dimensionless.

Table~\ref{tab:examples} gives real exterior solutions at the stated couplings. The first three rows use $q=3/4$ and satisfy both inequalities in Eq.~\eqref{eq:exterior_domain}. They have $1-\xi q^2=7/16$ at infinity, with $K>0$ throughout the exterior. The flat row uses $q=1/2$ and the exact reality criterion in Eq.~\eqref{eq:flat_reality}. All four satisfy the exterior convexity bound. High precision roots were substituted into the original lapse.

\begin{table}[ht]\centering\setlength{\tabcolsep}{7pt}\renewcommand{\arraystretch}{1.12}\caption{Active nonminimal metric black holes in the stated dimensionless units. The two timelike rows have the same action and electromagnetic charges. The last column separates the higher inverse power correction from the secondary mass scale.}\label{tab:examples}\begin{tabular}{lrrrrrr}\toprule Vacuum & $s$ & $q$ & $C$ & $M$ & $r_h$ & $10^4[r_h/(2M)-1]$\\\midrule Timelike & $-1/4$ & $3/4$ & $1.3125$ & $12.14887939$ & $24.30156254$ & $1.565474$\\ Null & $0$ & $3/4$ & $1.5625$ & $15.32812500$ & $30.65910598$ & $0.931615$\\ Spacelike & $1/4$ & $3/4$ & $1.8125$ & $19.89678955$ & $39.79541655$ & $0.461744$\\ Timelike, $C=1$ & $-1/4$ & $1/2$ & $1$ & $9.25628906$ & $18.51937933$ & $3.673829$\\\bottomrule\end{tabular}\end{table}

The two timelike rows illustrate Eq.~\eqref{eq:LV_horizon_response} within one action and at fixed charges. Their masses follow the secondary relation. The flat example has metric temperature $T_g\simeq0.00430196441/\ell_0$. The other rows illustrate the corresponding asymptotic causal vacua in their respective fixed potentials.

\section{A generating family at zero curvature coupling}\label{sec:minimal}
\subsection{Algebraic norm response and independent vector charge}
We now set $\xi=0$ in the covariant theory and consider the invariant mixed sector $Z\ne0$. The radial equation in Eq.~\eqref{eq:spherical_vector} gives $W=0$. Using the Maxwell first integral, this becomes
\begin{equation} V_X+\frac{P\Theta_X[Q+P\Theta(X)]}{r^4}=0.\label{eq:minimal_norm}\end{equation}
On Eq.~\eqref{eq:minimal_norm}, the $B_\mu B_\nu$ stress in Eq.~\eqref{eq:metric_eq} vanishes. Both kinetic stresses have $T^t{}_t=T^r{}_r$, and the metric difference is $G^t{}_t-G^r{}_r=-Ah'/(rh^2)=0$. Asymptotic flatness gives $h=1$, so $A=f$. The temporal vector equation then integrates as $(r^2U')'=0$, $r^2U'=-Q_B$, and $U=q+Q_B/r$. Its field strength is $H_{tr}=Q_B/r^2$. Thus the minimal construction includes an independent bumblebee field strength charge.

For a differentiable real solution of Eq.~\eqref{eq:minimal_norm}, the source is
\begin{equation} \rho=\frac{P^2+Q_B^2+[Q+P\Theta(X)]^2}{2r^4}+V(X).\label{eq:minimal_density}\end{equation}
Its pressures are $p_r=-\rho$ and $p_t=\rho-2V$. Writing $f=1-2m/r$, the temporal Einstein equation is $m'=\kappa r^2\rho/2$. Normalizing the mass at infinity gives
\begin{equation} f(r)=1-\frac{2M}{r}+\frac{\kappa}{r}\int_r^\infty x^2\rho(x)\dd x.\label{eq:minimal_quadrature}\end{equation}
Equations~\eqref{eq:minimal_norm}, \eqref{eq:minimal_density}, and \eqref{eq:minimal_quadrature} generate the mixed static spherical solution from the chosen functions $V$ and $\Theta$. Differentiating the source and using Eq.~\eqref{eq:minimal_norm} gives $\rho'=-2[P^2+Q_B^2+(Q+P\Theta)^2]/r^5$, so $p_t=-\rho-r\rho'/2$. This supplies the angular conservation identity; the angular Einstein component is also checked directly.

\subsection{The exact quadratic model}
Take $V=\lambda(X-s)^2/2$ and $\Theta=\eta(X-s)$, with $\lambda>0$. Letting $y=X-s$, the two algebraic equations are $\lambda y+\eta PE/r^2=0$ and $r^2E-\eta Py=Q$. Their simultaneous solution is
\begin{equation} E=\frac{\lambda Qr^2}{D(r)},\qquad X=s-\frac{\eta PQ}{D(r)},\qquad D(r)=\lambda r^4+\eta^2P^2.\label{eq:minimal_fields}\end{equation}
The denominator in Eq.~\eqref{eq:minimal_fields} is positive for $r>0$. The active dyonic response requires $\eta PQ\ne0$. Substitution in Eq.~\eqref{eq:minimal_density} combines the electric energy and potential into $\rho=(P^2+Q_B^2)/(2r^4)+Q^2/[2(r^4+a^4)]$, where $a^4=\eta^2P^2/\lambda$.

Define $\cH(r)={}_2F_1(1,1/4;5/4;-a^4/r^4)$ and its radial primitive $\cI(r)=\int_r^\infty x^2\dd x/(x^4+a^4)=\cH(r)/r$. Inserting this source in Eq.~\eqref{eq:minimal_quadrature} yields
\begin{equation} f(r)=1-\frac{2M}{r}+\frac{\kappa(P^2+Q_B^2)}{2r^2}+\frac{\kappa Q^2}{2r^2}\cH(r).\label{eq:minimal_metric}\end{equation}
The line element is Eq.~\eqref{eq:ansatz} with $A=f$ and $h=1$. Together with the electric field~\eqref{eq:minimal_fields} and the magnetic monopole, the complete vector is
\begin{equation} B=U\,\dd t+\varepsilon\frac{\sqrt{U^2+fX}}{f}\dd r,\qquad U=q+\frac{Q_B}{r}.\label{eq:minimal_vector}\end{equation}
The electric potential is $A_t=Q\cI(r)$. The constants $M,Q,P,Q_B,q$ are independent in this minimal family, within the horizon and reality domain. Unlike Eq.~\eqref{eq:secondary_parameters}, its norm response imposes no secondary mass relation. These fields satisfy all metric and covector components and the norm relation for arbitrary $Q_B$. They give the complete invariant mixed static spherical sector of this quadratic model on intervals with $Z\ne0$, including smooth extensions through isolated zeros.

The minimal metric~\eqref{eq:minimal_metric} is independent of $s$ and $q$, while its bumblebee profile~\eqref{eq:minimal_vector} carries those vacuum data. Substituting $s=-b^2,b^2,0$ into Eq.~\eqref{eq:minimal_fields} gives the three asymptotic causal prescriptions. An active $s=0$ field has a varying local norm. A globally null mixed field instead has $X=0$ at every radius and selects $\eta PQ=0$ in this quadratic model.

\subsection{Nonlinear electromagnetic correspondence and exact limits}
The quadratic algebraic response has a direct electromagnetic representation. In its $W=0$ sector, $y=-\eta\cJ/(4\lambda)$ and $-\lambda y^2/2-\eta y\cJ/4=\eta^2\cJ^2/(32\lambda)$. The resulting Lagrangian is $-F^2/4+\eta^2\cJ^2/(32\lambda)$. For $Q_B=0$, Eq.~\eqref{eq:minimal_metric} reproduces the established quasitopological electromagnetic dyon \cite{LiuMaiLiLu2020,CisternaGiribetOlivaPallikaris2020,Hod2024}.

In the convention $[R-\alpha_1F^2-\alpha_2((F^2)^2-2\,{\rm tr}F^4)]/(2\kappa)$, the parameter identification is $\alpha_1=\kappa/2$, $\alpha_2=\kappa\eta^2/(8\lambda)$, $p_{\rm lit}=P$, and $q_{\rm lit}=\kappa Q/2$. The four dimensional identity $(F^2)^2-2\,{\rm tr}F^4=-\cJ^2/2$ fixes this map. A nonzero $Q_B$ supplies an additional Maxwell type stress through the dynamical bumblebee field. The complete vector, its causal vacuum values, and its future horizon extension supplement the known metric representation.

The algebraic correspondence identifies the spherical background equations and electromagnetic stress. The original action also contains the independent kinetic term $-H_{\mu\nu}H^{\mu\nu}/4$ and the vector perturbations. Its full perturbation equations follow from the independent metric and covector variations.

At large radius, $\cH=1-a^4/(5r^4)+a^8/(9r^8)+O(r^{-12})$, so the first interaction correction to the Maxwell lapse is $-\kappa Q^2a^4/(10r^6)$. For $a^4/r^4<1$, the alternating series $\cH=\sum_{n\geq0}(-a^4/r^4)^n/(4n+1)$ has remainder bounded after order $N$ by $(a^4/r^4)^{N+1}/[4(N+1)+1]$. This also bounds a compact approximation obtained from Eq.~\eqref{eq:minimal_metric}.

Setting $\eta=0$ gives $X=s$ and the Reissner Nordstr\"om lapse with total charge coefficient $\kappa(P^2+Q_B^2+Q^2)/2$. The choices $P=0$ or $Q=0$ give inactive electromagnetic sectors, while $Q_B=0$ gives a closed bumblebee field. Taking $P=Q=Q_B=0$ gives Schwarzschild with a real constant norm vector. The configuration $B_\mu=0$ is separate: it has $V(0)=\lambda s^2/2$ and $\Theta(0)=-\eta s$. With $\widehat Q=Q+P\Theta(0)$, its exact lapse is $f_0=1-2M/r+\kappa(P^2+\widehat Q^2)/(2r^2)-\kappa V(0)r^2/3$.

\subsection{Optical propagation in the minimal sector}
The correspondence supplies an explicit propagation domain. Put $\alpha_{\rm em}=\eta^2/\lambda>0$. The reduced electromagnetic density has the extraordinary optical inverse metric $\mathcal G_{\rm em}^{\mu\nu}=g^{\mu\nu}-\alpha_{\rm em}\widetilde F^{\mu\rho}\widetilde F^\nu{}_{\rho}$ in addition to the ordinary metric cone. In the radial orthonormal frame its radial speed is unity and its angular speed squared is $(1-\alpha_{\rm em}E_{\rm loc}^2)/(1+\alpha_{\rm em}B_{\rm mag}^2)$. A common physical static time for this mode follows from $\alpha_{\rm em}E_{\rm loc}^2<1$ throughout the exterior. Since $E_{\rm loc}=Qr^2/(r^4+a^4)$ and $a^4=\alpha_{\rm em}P^2$, the charge bound $|Q|<2|P|$ supplies a sufficient domain for every positive radius. For $Q^2>4P^2$, a regular exterior domain follows from $r_h>r_{\rm opt,+}$, with $r_{\rm opt,+}^4=\alpha_{\rm em}[Q^2-2P^2+|Q|\sqrt{Q^2-4P^2}]/2$.

This optical polarization also appears in the constrained minimal vector matter system in local geometric optics about a $W=0$, $Q_B=0$ background. For a local vector $b_\mu$ and wave covector $n_\mu$ with $b\cdot n\ne0$, the divergence of the linearized vector equation gives $\delta W=0$, or $\lambda\delta X+\eta\delta\mathcal J/4=0$. A longitudinal vector amplitude and electromagnetic amplitude $a^\nu=n_\mu\widetilde F^{\mu\nu}$ give $n^2-\alpha_{\rm em}(n_\mu\widetilde F^{\mu\nu})(n_\rho\widetilde F^\rho{}_{\nu})=0$. The accompanying calculations derive this mixed mode explicitly. The exterior optical condition specifies this polarization's propagation domain. The full vector system and the nonminimal curvature mixing supply the remaining characteristic equations.

\subsection{Horizon structure of the minimal comparison family}
The metric~\eqref{eq:minimal_metric} also gives a useful horizon comparison. Put $p=\kappa(P^2+Q_B^2)>0$, $e=\kappa Q^2$, and $\mathfrak a=a^4>0$. Its horizons satisfy $M=M_H(r)$, where $M_H=r/2+p/(4r)+e\cI(r)/4$. Stationary radii have $x=r^2$ satisfying $2x^3-(p+e)x^2+2\mathfrak a x-p\mathfrak a=0$. Three positive stationary radii exist when $e>8p$ and $\mathfrak a_-<\mathfrak a<\mathfrak a_+$, with $\mathfrak a_\pm=[e^2+20pe-8p^2\pm\sqrt{e(e-8p)^3}]/32$.

Let $r_1<r_2<r_3$ be the corresponding radii, with minima at $r_1,r_3$ and a maximum at $r_2$. Four simple horizons occur for $\max\{M_H(r_1),M_H(r_3)\}<M<M_H(r_2)$. The point $e=8p$, $\mathfrak a=27p^2/4$, and $r_\star=\sqrt{3p/2}$ gives a quartically degenerate horizon when $M=M_H(r_\star)$. These structures belong to the known nonlinear electromagnetic geometry \cite{LiuMaiLiLu2020,Hod2024}. The strictly increasing nonminimal lapse in Eq.~\eqref{eq:nonminimal_metric} instead has the single horizon established by Eq.~\eqref{eq:nonminimal_horizon}.

For the largest simple minimal root, $T_h=[1-p/(2r_h^2)-er_h^2/(2(r_h^4+\mathfrak a))]/(4\pi r_h)$. The curvature term at $\xi=0$ gives entropy $\mathcal A_h/(4G)$ \cite{Wald1993,IyerWald1994}. Thermodynamic variations of the vector data also specify their boundary conditions.

The optical domain gives a further distinction among the multiple horizon geometries. Table~\ref{tab:minimal_optical_examples} uses $\kappa=P=1$, $Q_B=0$, $\lambda=1$, $s=0$, and $q=1$ in the corresponding dimensionless units, with $\eta=\sqrt{a^4}$. Both rows have four simple metric horizons and real vector exteriors. The first has an interval with $\alpha_{\rm em}E_{\rm loc}^2>1$ outside its largest metric root. The second places the affected optical interval inside that root, and its exterior satisfies the stated mixed mode condition. These exterior statements specify the local polarization studied here; global causality of pure nonlinear electrodynamics imposes its additional conditions \cite{RussoTownsend2026BlackHoles}.

\begin{table}[ht]\centering\setlength{\tabcolsep}{7pt}\renewcommand{\arraystretch}{1.12}\caption{Four metric horizon examples and their exterior optical domains. The last column evaluates the mode condition at the outer metric horizon.}\label{tab:minimal_optical_examples}\begin{tabular}{rrrrrr}\toprule $Q^2$ & $a^4$ & $M$ & $r_h$ & $r_{\rm opt,+}$ & $\alpha_{\rm em}E_{\rm loc}^2(r_h)$\\\midrule $10$ & $9.1$ & $2.26187449$ & $1.88243220$ & $2.90934471$ & $2.43630723$\\ $100$ & $100$ & $9.44806128$ & $15.67561364$ & $9.94936153$ & $0.16506860$\\\bottomrule\end{tabular}\end{table}

\section{Complementary configurations and known limits}\label{sec:comparison}
\subsection{A fixed norm solution with a multiplier potential}
For comparison, use $V=\zeta(x)(X-s)/2$ with an independently varied multiplier $\zeta$, take $\Theta=\eta(X-s)$, and set $P=0$. The norm is fixed by its own equation. Defining $C_\zeta=1+\xi(s+q^2)$ and $d_\zeta=\kappa Q^2C_\zeta/[2(1+\xi s)]$, the exact geometry is
\begin{equation} \dd s^2=-F_\zeta\dd t^2+\frac{C_\zeta}{F_\zeta}\dd r^2+r^2\dd\Omega^2,\qquad F_\zeta=1-\frac{2M}{r}+\frac{d_\zeta}{r^2}.\label{eq:multiplier_metric}\end{equation}
Its fields are $E=Q\sqrt{C_\zeta}/r^2$, $B=q\,\dd t+\varepsilon\sqrt{C_\zeta}\sqrt{q^2+sF_\zeta}\dd r/F_\zeta$, and $\zeta=-\xi d_\zeta/(\kappa C_\zeta r^4)$. The complete field equations and $X=s$ hold for each causal norm. The domain is $C_\zeta>0$, $1+\xi s\ne0$, and $q^2+sF_\zeta\geq0$. For $1+\xi s>0$, $M>0$, and $M^2\geq d_\zeta$, the horizon radii are $r_\pm=M\pm\sqrt{M^2-d_\zeta}$.

The multiplier response is part of Eq.~\eqref{eq:multiplier_metric}. A stationary smooth potential with $V_X(s)=0$ selects $\xi d_\zeta=0$ in this closed charged configuration. At $Q=0$, the metric agrees with the mixed vacuum solutions, and its $q=0$ spacelike exterior gives the radial Casana geometry \cite{Casana2018,MalufNeves2021,ZhuLiClassification2026}. Here the Chern--Simons coefficient vanishes on the fixed norm background. This comparison distinguishes the role of the norm potential from the active norm gradient in Eq.~\eqref{eq:nonminimal_fields}.

\subsection{Pure orientations and exceptional differential systems}
A pure orientation is distinct from the causal norm of a mixed vector. A fixed nonzero radial spacelike norm gives $B=b\sqrt{g_{rr}}\dd r$, which is singular as a covector in a regular ingoing chart at an ordinary horizon. A varying norm can support a smooth radial field. In the minimal quadratic family with $q=Q_B=0$, a simple horizon admits this possibility when $s=\eta PQ/[\lambda(r_h^4+a^4)]>0$ and $\eta PQ>0$. Then $X_h=0$, $X'_h/f'_h>0$, and $B=\sqrt{X/f}\dd r$ is finite there. The active profile has $X'_h\ne0$, so this tuning alone is insufficient at a degenerate horizon.

For a mixed minimal vector with $U_h>0$, the regular ingoing form is $B=U\,\dd v+X\dd r/[\sqrt{U^2+fX}+U]$. Its horizon value is $U_h\dd v+X_h\dd r/(2U_h)$. This gives the future extension of Eq.~\eqref{eq:minimal_vector}. A pure temporal field instead requires its own radial system because the step $W=0$ used $Z\ne0$.

At $\xi=0$, let $\dd s^2=-e^{2\delta_t}f\dd t^2+\dd r^2/f+r^2\dd\Omega^2$, $B=u(r)\dd t$, and $f=1-2m/r$. Then $X=-e^{-2\delta_t}u^2/f$. Define $\mathcal Z=Q+P\Theta(X)$ and $W=V_X+P\Theta_X\mathcal Z/r^4$. The electric amplitude is $E=e^{\delta_t}\mathcal Z/r^2$, and the energy density is $\rho=(P^2+\mathcal Z^2)/(2r^4)+e^{-2\delta_t}u'^2/2+V-2WX$. The independent equations are
\begin{equation} \begin{aligned} m'&=\frac{\kappa r^2\rho}{2},&\delta_t'&=-\frac{\kappa rWX}{f},\\ (r^2e^{-\delta_t}u')'&=\frac{2r^2e^{-\delta_t}}{f}Wu.&& \end{aligned}\label{eq:temporal_system}\end{equation}
A regular horizon with finite $\delta_t$ has $u=O(f)$ and $X=O(f)$. The source $W$ in Eq.~\eqref{eq:temporal_system} preserves temporal configurations beyond the algebraic mixed construction.

At nonzero $\xi$, a purely radial closed field has $q=0$ and generally varying $h$. Its system includes Eq.~\eqref{eq:norm_reduction}, the Maxwell first integral~\eqref{eq:first_integrals}, and
\begin{equation} \begin{aligned} h-(1+\xi X)(A+rA')-\xi rAX'-\frac{\xi r^2A'X'}4&=\kappa hr^2V+\frac{\kappa r^2E^2}{2}+\frac{\kappa hP^2}{2r^2},\\ V_X+\frac{P\Theta_XE}{r^2\sqrt h}&=\frac{\xi}{2\kappa}\left(R^t{}_t+\frac{Ah'}{rh^2}\right). \end{aligned}\label{eq:radial_system}\end{equation}
The Ricci expression is given in Eq.~\eqref{eq:ricci_difference}. Equations~\eqref{eq:temporal_system} and \eqref{eq:radial_system} state the separate differential sectors explicitly, with their own boundary conditions.

\subsection{The contribution of the varying norm construction}
The nonminimal solution~\eqref{eq:nonminimal_metric} couples a closed mixed vector to active electric and magnetic fields through a varying norm. Its coefficient equations determine the potential, the secondary charges, and the higher inverse powers of the lapse. The fixed norm vacuum classification of Zhu and Li assumes a stationary potential vacuum with constant $X$ \cite{ZhuLiClassification2026}. The present solution has $X=s+c/r$ and the electromagnetic source in Eq.~\eqref{eq:nonminimalmaster}, placing it in a different matter and norm sector.

Charged bumblebee constructions with parity even vector electromagnetic couplings supply other exact solutions \cite{LiuCharged2025,LiuNull2026}. The nonlinear electromagnetic analysis of Li and L\"u uses a radial fixed norm vector and parity even electromagnetic interactions \cite{LiLuNLED2026}. Here the temporal component is nonzero, the norm varies, and the coefficient multiplies the parity odd invariant $\cJ$.

The minimal result~\eqref{eq:minimal_metric} has a complementary role: it realizes the known screened dyonic geometry with a dynamical bumblebee vector and an independent field strength charge. Its nonlinear electromagnetic correspondence is exact in the algebraic sector. The nonminimal potential~\eqref{eq:nonminimal_model} keeps the curvature term in the norm equation and gives the separate inverse fourth and fifth lapse corrections. Dynamical axion black holes also contain a parity odd electromagnetic coupling, with their own scalar dynamics \cite{Fernandes2019}.

\section{Conclusion}\label{sec:conclusion}
We constructed exact static and spherically symmetric dyonic black holes in metric bumblebee gravity with a gauge invariant Chern--Simons interaction generated by the dynamical vector norm. Using xAct and xTras, we derived the independent metric and covector equations, including the norm dependent parity odd stress. In the closed mixed sector, the field equations determined the radial metric product, gave $X=s+c/r$, and reduced the metric problem to a linear differential equation.

The reconstructed potential identified a degenerate local minimum and fixed secondary mass and charge relations within one action. Its vacuum condition removed the inverse second and third lapse powers and selected inverse fourth and fifth power corrections with nonzero electric and magnetic Coulomb amplitudes. Direct integration in the fixed theory established completeness within the stated asymptotically normalized closed mixed sector. For $\xi c<0$, $L>0$, and $C>0$, we proved the existence of a unique simple metric horizon with $r_h>2M$ and constructed smooth future extensions of the complete fields.

Moreover, we obtained real exteriors approaching timelike, spacelike, and nonzero null vacua. The induced Chern--Simons coefficient remained spacelike in each static exterior, while the vector curvature response determined both the asymptotic solid angle and the higher inverse powers of the curvature. Timelike configurations supported asymptotically flat metrics for both signs of the curvature coupling. The negative coupling examples supplied complementary real exteriors with their own interior reality boundary. An exact normalized horizon relation separated the geometric correction from the secondary mass scale and bounded that correction throughout the convex exterior domain. In the positive coupling flat timelike family, global vector reality bounded the normalized correction at cubic order in a small Lorentz violating norm amplitude.

The radial tensor principal action identified propagation surfaces distinct from the metric horizon. The flat positive coupling example had two radial tensor characteristic surfaces inside its metric horizon, while the negative coupling domain admitted a unique exterior tensor surface when $K(r_h)>0$. We determined the metric surface gravity temperature and evaluated the conserved energy at fixed asymptotic data. Exact radial conservation, including electric and magnetic work, verified the surface charge normalization. The future extension of the vector also specified its bifurcation regularity class and the role of the full horizon charge in its entropy interpretation.

In addition, we integrated the minimal quadratic model in the invariant mixed spherical sector. Its metric reproduced the known quasitopological electromagnetic dyon, while the complete bumblebee configuration supplied an independent vector field strength charge and explicit causal profiles. The optical analysis identified an extraordinary polarization and its exterior propagation bound. Explicit four metric horizon examples placed the affected optical interval either outside or inside the largest metric root. The multiplier comparison and the separate temporal and radial systems specified the complementary norm and orientation sectors. In this manner, the varying norm construction enlarged the exact bumblebee black hole family and gave its Lorentz violating curvature, conserved energy, and radial propagation properties explicitly.


\section*{Acknowledgments}
\hspace{0.5cm} A. A. Araújo Filho is supported by Conselho Nacional de Desenvolvimento Cient\'{\i}fico e Tecnol\'{o}gico (CNPq) -- [150223/2025-0].

\section*{Data Availability Statement}

The analytical expressions and numerical tables are presented in the manuscript. The accompanying symbolic calculations derive the field equations and radial integrations and evaluate the full component residuals, propagation diagnostics, surface charges, and numerical horizons.

\preparepaperbibliography
\bibliography{main}

\end{document}